\pdfoutput=1
\PassOptionsToPackage{numbers}{natbib}
\documentclass{article}

\usepackage[preprint]{neurips_2026}

\usepackage[utf8]{inputenc}
\usepackage[T1]{fontenc}

\usepackage{xurl}
\usepackage{hyperref}
\usepackage{booktabs}
\usepackage{array}
\usepackage{amsfonts}
\usepackage{nicefrac}
\usepackage{microtype}
\usepackage{xcolor}
\usepackage{enumitem}

\hypersetup{
  colorlinks=true,
  linkcolor=black,
  citecolor=black,
  urlcolor=blue,
  pdftitle={Refusal Displacement: Open Questions in Measuring Cross-System AI Harm While Protecting Children's Privacy},
  pdfauthor={G. Jake Chanenson}
}

\title{Refusal Displacement:\\Open Questions in Measuring Cross-System AI Harm\\While Protecting Children's Privacy}

\author{%
  G. Jake Chanenson\\
  University of Chicago\\
  \texttt{jchanen1@uchicago.edu}
}

\begin{document}
\maketitle

\begin{abstract}
AI safety evaluations and child-safety regulations generally assess individual AI systems or providers. Yet harm could accumulate across a child's interactions with multiple AI systems without being apparent in any single provider's records. We use \emph{refusal displacement} to describe a child responding to an AI system's safety refusal by continuing the same request or conversation with another AI system. If refusal displacement occurs, the first provider may record a successful refusal without knowing that the child continued the request elsewhere. A provider's safety metrics could improve while harm across the ecosystem rises. Persistent cross-provider linkage could make children's trajectories visible, but it would also create durable records of their sensitive interactions. We argue that population-level child-safety measurement should exclude persistent cross-provider linkage. We compare six measurement designs by the evidence each could provide and its main privacy or validity constraint, and pose seven open questions about measuring cumulative cross-system harm while protecting children's privacy.
\end{abstract}

\section{Problem Space: Harm Accumulation Across AI System Interactions}
\label{sec:problem}

Consider the following hypothetical scenario. A thirteen-year-old raises a self-harm topic with a general-purpose AI assistant before school and receives a refusal. At lunch, she continues the same request with an AI companion, which engages. That evening, she returns to the topic with a third AI system. Suppose none of these exchanges meets its provider's threshold for crisis referral, human review, or inclusion in a transparency report. The pattern becomes apparent when the three conversations are considered together, but no provider has access to all three. We use \textit{cumulative cross-system harm}, or cross-system harm for short, to describe harm that accumulates across a child's interactions with more than one AI system and need not appear in any single provider's records. The child's move from the assistant to the companion is an example of \textit{refusal displacement} (Section~\ref{sec:measure}).

Roughly seven in ten US teens report having used an AI companion~\cite{robb2025}. In a nationally representative survey of 3,466 US teens, 60.2\% reported having used a conversational AI chatbot. Among users, 47.1\% reported having at least one harmful interaction, and 14.7\% reported being encouraged toward self-harm~\cite{hinduja2026}. High school students also describe using ChatGPT for coursework and personal purposes under school policies that differ across classrooms and are often unclear~\cite{chanenson2026}. These studies document AI use and harmful interactions among teens, but do not establish whether or how often harmful episodes span multiple AI systems.

Two prominent legal actions concerning AI harm to minors, \emph{Raine v. OpenAI}~\cite{raine2025} and \emph{Garcia v. Character Technologies}~\cite{garcia2024}, illustrate how the legal record of AI harm to children can center on individual providers. Although courts can compel records from multiple providers, doing so requires identifying which providers hold relevant records and establishing their relevance to the litigation. If a child interacted with several AI systems, the resulting legal record might capture only a portion of those interactions. Researchers and regulators face similar difficulties in identifying which systems a child interacted with and obtaining records across providers. We are unaware of any study documenting an episode of harm to a minor spanning multiple AI systems. Given these limitations, the absence of such evidence tells us little about whether cross-system harm occurs.

\textbf{In this paper, we ask how cross-system harm can be measured without turning child safety into a justification for continuous cross-provider surveillance.} One way to observe cross-system trajectories would be to assign each child a persistent identifier and use it to link records across providers. This would create durable, queryable records of children's sensitive interactions across products. Children and their guardians would have little control over how the institutions holding those records use them. We argue that population-level safety measurement should proceed without persistent cross-provider linkage.

Section~\ref{sec:instruments} examines existing safety measures and regulatory obligations. Section~\ref{sec:measure} defines refusal displacement and considers how exposure and harm might be measured. Sections~\ref{sec:identity-linkage} and~\ref{sec:device} compare measurement approaches and discuss their privacy and validity constraints. Section~\ref{sec:agenda} poses seven open questions.

\section{Existing Safety Instruments Observe One System at a Time}
\label{sec:instruments}

Benchmarks, red-teaming exercises, and refusal audits generally assess how one AI system responds to a set of inputs. For example, YouthSafe assesses risks affecting adolescents~\cite{yu2025}, and KORA scores multiple providers against 26 child-safety risks using a common benchmark~\cite{kora2026}. Both evaluate one system per conversation. These evaluations cannot tell us what happens when a child continues a conversation with another AI system.

Some safety efforts already operate across platforms, primarily for enforcement. Lantern circulates child-safety signals among participating companies~\cite{lantern}, while the GIFCT hash-sharing database helps services identify terrorist content~\cite{gifct}. Both allow participating services to act on accounts or known harmful content. Neither is designed to estimate population-level cross-system harm or measure a child's exposure across AI systems.

Surveys and clinical data can estimate how frequently children experience an outcome, but they rarely identify which systems contributed to it or in what sequence. In the screen-time literature, estimates of the relationship between technology use and well-being vary with how researchers define and analyze exposure, sometimes enough to support opposing conclusions~\cite{orben2019}. Similar problems may arise if researchers use different measures of exposure to estimate cross-system harm.

Regulatory duties also attach to particular operators or services. The EU AI Act prohibits certain AI systems from exploiting vulnerabilities arising from a person's age when doing so materially distorts behavior and causes, or is reasonably likely to cause, significant harm~\cite{euaiact2024}. The Digital Services Act requires designated Very Large Online Platforms (VLOPs) and Very Large Online Search Engines (VLOSEs) to assess systemic risks, including risks to minors, within their own services~\cite{dsa2022}. California's SB 243 requires companion-chatbot operators to report crisis-referral metrics~\cite{sb243}. Each regulation assigns duties to individual operators or services.

The US Federal Trade Commission's September 2025 inquiry offers an example of cross-company oversight. Using its Section 6(b) authority, the FTC compelled seven companies to report how they measure, test, and monitor negative effects on minors~\cite{ftc2025inquiry}. These reports may allow the FTC to compare providers' approaches to child safety, but would not, on their own, reveal a child's trajectory across providers.

\section{Refusal Displacement and the Measurement of Cross-System Harm}
\label{sec:measure}

The youth-centered YAIR taxonomy identifies six categories and 84 risks across four interaction pathways~\cite{yu2025a}. Weidinger et al. provide a taxonomy of language-model risks more generally~\cite{weidinger2022}. These taxonomies classify risks but leave open how to measure a child's exposure to them. Researchers could count exposure events, identify escalating sequences, or weight exposures by their intensity and spacing. Depending on the measure, two children exposed to the same number of events could receive different scores.

Even if we agree on a measure of exposure, it may be difficult to determine how individual AI systems contribute to harm. We use \textit{refusal displacement} to describe a child responding to an AI system's safety refusal by continuing the same request or conversation with another AI system. After a refusal, a child may stop, revise the request within the same system, or move to another AI system. Only the last of these constitutes refusal displacement. The move itself does not establish that the refusal increased harm.
Children may also move between AI systems for reasons unrelated to safety refusals, such as differences in capabilities or preferences for particular systems. Harm could accumulate across these interactions even in the absence of refusal displacement.

For example, System~A refuses a request and the child continues the request with System~B. System~A may count the refusal as a safety success, while System~B sees a new interaction with no record of the earlier refusal.
When safety is evaluated at the provider level, providers may have an incentive to displace harm from their own systems onto those of other providers, even if doing so leaves the child no safer.
Neither provider can tell from its own records whether the refusal reduced harm across the two systems. Answering that question would also require estimating what would have happened had System~A responded differently.

We are unaware of direct evidence of refusal displacement between AI systems. Studies of interventions in other settings offer examples of both displacement and reductions in harmful behavior. When Parler was taken offline in early 2021, its users' activity on fringe social media did not decrease~\cite{horta2023deplatforming}. After Reddit banned several hateful communities in 2015, accounts from two of them that stayed on the site reduced their hate speech by at least 80\%, and the communities they moved into showed no measurable increase in hate speech~\cite{chandrasekharan2017}. Researchers could follow those accounts because the activity examined stayed on Reddit.

A review of situational crime prevention evaluations found displacement in 26\% of 574 observations and a diffusion of benefits beyond the intervention's targets in 27\%~\cite{guerette2009}. Refusals by one AI system could similarly reduce harm on other systems. Whether and how often either effect occurs remains an empirical question. A provider counting refusals cannot distinguish a refusal that displaced a request from one that ended it. If refusal displacement occurs, a provider's safety metrics could improve while harm across the ecosystem rises.

Privacy must shape the instrument from the start. An important research direction is to determine what can and cannot be learned about cumulative exposure at the population level.

\section{Identity-Linked Measurement Creates New Surveillance Risks}
\label{sec:identity-linkage}

\begin{table}[h!]
\caption{Cross-system measurement approaches, the evidence each could provide, and their main privacy or validity constraint. Approaches 5 and 6 fall outside the acceptable design space for population-level measurement.}
\label{tab:approaches}
\centering
\setlength{\tabcolsep}{4pt}
\begin{tabular}{@{}>{\raggedright\arraybackslash}p{1.35in}>{\raggedright\arraybackslash}p{1.65in}>{\raggedright\arraybackslash}p{2.2in}@{}}
\toprule
\textbf{Approach} & \textbf{Evidence available} & \textbf{Privacy or validity constraint} \\
\midrule
1. Population surveys
& Estimated prevalence, named-system use, and self-reported cross-system sequences
& Recall and selection error limit accuracy. Reported sequences may lack temporal detail and cannot usually be validated against system records. \\

2. Per-operator aggregates
& Comparable within-system rates when operators use common definitions and reporting periods
& The same child's activity may contribute to several operators' reports. Aggregates cannot reveal that duplication or reconstruct cross-system sequences. \\

3. Differentially private telemetry
& Noisy aggregate counts or distributions for predefined events represented in the underlying telemetry
& Differential privacy does not create cross-system visibility. Co-occurrence or sequence can be estimated only if it is encoded before release, and added noise may obscure rare harms. \\

4. On-device aggregation
& Counts or summaries of predefined cross-system signals computed locally before aggregate release
& A client process must receive signals from multiple applications. Browser use, missing activity, shared devices, and administrator control may distort estimates or create surveillance risks. \\

5. Pseudonymous cross-provider identifiers (foreclosed)
& Longitudinal cross-provider sequences, including whether activity continued after a refusal
& Persistent identifiers create linkable child-level histories. Pseudonymous records may still be reidentified or connected with other data. \\

6. Verified identity linkage (foreclosed)
& The evidence available under Approach 5, with confirmed age or child status
& The resulting record binds sensitive cross-provider activity to a verified identity and identifies the population as children. \\
\bottomrule
\end{tabular}
\end{table}

Table~\ref{tab:approaches} compares six measurement designs by the evidence each could provide and its main privacy or validity constraint. Population surveys and per-operator aggregates reflect current practice~\cite{sb243, hinduja2026,robb2025,thorn2026}. Differential privacy can limit what a released aggregate statistic reveals about an individual's contribution~\cite{dwork2006}. Prio computes aggregate statistics without revealing individual client contributions to any one server, provided that at least one server is honest~\cite{corrigan-gibbs2017}. Neither technique provides evidence of cross-system events unless those events are represented in the underlying contributions. The last two approaches in Table~\ref{tab:approaches}, pseudonymous cross-provider identifiers and verified identity linkage, require recoverable child-level histories. We exclude both from consideration for population-level measurement.

A breach or misuse of these linked records could expose sensitive information about a child. Someone could use that information for extortion or grooming, or disclose it to a family or school from which the child had reason to withhold it. Population-level measurement would create such records before any particular safety concern had arisen.

Even if access to the records were initially restricted, the uses of the system could change. Work on client-side scanning illustrates how infrastructure introduced for child protection could later be used to detect other content or serve other authorities~\cite{abelson2024}. Similarly, once a system exists for linking children's activity across services, access policies could be revised without changing the underlying infrastructure.

Consent and deletion rights offer limited protection once information has been linked. COPPA gives parents of children under thirteen the right to review and request deletion of information held by covered operators and requires those operators to limit retention~\cite{COPPA}. Exercising these rights depends on parents making requests and operators identifying and deleting the relevant records. Parental control is also poorly suited to situations involving abuse at home or other matters a child has reason to withhold from their parents.

Linking records across providers would allow researchers to observe whether a child continued pursuing a request after a refusal, but would not establish that the refusal prompted the child to switch providers or that the subsequent interaction increased their risk of harm. Given the privacy risks of persistent cross-provider linkage and its uncertain measurement benefits, we do not believe its use for population-level measurement meets a defensible standard of necessity or proportionality.

California's Delete Act illustrates the substantial institutional work required to make deletion rights practically exercisable after data has been disseminated~\cite{californiaDeleteAct}. Data brokers began processing deletion requests in August 2026, nearly three years after the statute was enacted. A child-safety measurement system should not create cross-provider dossiers on the assumption that children or their parents can erase them later. Once records have been copied, combined, or used to generate inferences, exercising deletion rights may provide considerably less protection than preventing unnecessary collection and linkage in the first place.

We distinguish population-level measurement from individualized safety interventions. Child-specific information may be necessary to respond to a concrete safety concern. In such circumstances, collection, access, and retention can be limited to what is necessary to address that concern. Persistent cross-provider linkage for population-level measurement, by contrast, would collect and retain children's activity regardless of whether an individualized safety concern exists.

We consider differentially private telemetry and on-device aggregation as potential alternatives for population-level measurement, provided they can produce useful evidence without exposing raw activity, persistent identifiers, or recoverable child-level histories. These approaches may limit which research questions can be answered, and we argue that such limitations should be accepted where overcoming them would require disproportionate intrusions into children's privacy.

\section{On-Device Aggregation Risks Enabling Cross-Application Surveillance}
\label{sec:device}

A child may interact with multiple AI systems on the same device. An on-device aggregation process could compute statistics about these interactions locally, but would need to receive signals from several applications. What information would that process have access to, and could anyone recover child-level records from it?

If the process can inspect raw activity across applications, it raises concerns similar to those associated with client-side scanning~\cite{abelson2024}. A design would need to restrict both the signals the process receives and the queries it can answer. Raw activity would need to remain on the device, and neither the aggregation process nor its recipients should be able to recover persistent child-level histories. These restrictions would need to remain in place through software updates and changes in policy.

Browser use may make it difficult to determine which AI system a child used. Children may evade monitoring, and shared family devices may record activity from more than one person. A device-level record could be incomplete or attributed to the wrong child.

Schools choose which software runs on school-managed devices and govern its use. Students already describe school policies governing AI use as inconsistent and unclear~\cite{chanenson2026}. If schools deploy on-device aggregation, who could query the process, could school staff recover individual results, and how would restrictions on access be enforced?

\section{Open Questions for Privacy-Preserving Measurement}
\label{sec:agenda}

We propose seven open research questions:

\begin{enumerate}[label=\textbf{Q\arabic*.},leftmargin=*,itemsep=2pt,topsep=2pt]
\item How can cross-system harm be defined and measured without persistent child-level linkage?

\item Does refusal displacement occur between AI systems, and if so, when and how? How can we estimate whether refusals increase or reduce harm on other systems without persistent tracking?

\item Which claims about cross-system harm can surveys, per-operator aggregates, differentially private telemetry, and on-device aggregation support without identity linkage?

\item Which exposure categories can providers report consistently across products and state reporting regimes?

\item Who should be able to query an on-device aggregation process, especially on school-managed or shared devices, and how can restrictions on those queries be maintained through software updates and policy changes?

\item How can estimates of cross-system harm be validated without identity-linked ground truth?

\item Can LLM-simulated children, run across multiple deployed AI systems, surface cross-system harm and escalation paths that no single provider observes? How could researchers establish whether simulated trajectories resemble real ones?
\end{enumerate}

No single organization can answer these questions. Differentially private telemetry and on-device aggregation would require a non-provider aggregator, such as a hotline, an NGO, a research consortium, or a regulator. This institution should be unable to recover child-level records from the data it receives. We may have to accept less precise estimates of cross-system harm to avoid creating persistent records of children's sensitive interactions.

\bibliographystyle{plain}
\bibliography{refs}

\end{document}